\documentclass[letterpaper]{article} 
\usepackage{aaai2027}  
\usepackage[hyphens]{url}  
\usepackage{graphicx} 
\usepackage{natbib}  
\usepackage{caption} 
\usepackage{algorithm}
\usepackage{algorithmic}
\usepackage{multirow}
\usepackage{newfloat}
\usepackage{listings}

\DeclareCaptionStyle{ruled}{labelfont=normalfont,labelsep=colon,strut=off} 
\floatstyle{ruled}
\newfloat{listing}{tb}{lst}{}
\floatname{listing}{Listing}
\usepackage{booktabs}
\usepackage{amsmath}
\usepackage{amssymb}
\usepackage{arydshln}

\usepackage{tcolorbox}
\tcbuselibrary{breakable}
\usepackage{enumitem}
\usepackage{newfloat}
\usepackage{listings}
\DeclareCaptionStyle{ruled}{labelfont=normalfont,labelsep=colon,strut=off} 
\floatstyle{ruled}
\newfloat{listing}{tb}{lst}{}
\floatname{listing}{Listing}
\title{LISTEN: A General Listwise Speech Reward Model \\with Test-Time Position Debiasing}

\author{
    Songcheng Xu\textsuperscript{\rm 1,2},
    Yunzhe Hao\thanks{Project leader.}\corresponding\textsuperscript{\rm 2},
    Hao Gu\textsuperscript{\rm 3},
    Jun Yuan\textsuperscript{\rm 2},
    Zhengkun Tian\textsuperscript{\rm 2},\\
    Xiaocheng Yang\textsuperscript{\rm 2},
    Jinkun Chen\textsuperscript{\rm 2},
    Ye Bai\textsuperscript{\rm 2},
    Zhao You\textsuperscript{\rm 2},
    Shidong Shang\textsuperscript{\rm 2}
}
\affiliations{
    \textsuperscript{\rm 1}School of Computer Science, Peking University, Beijing, China\\
    \textsuperscript{\rm 2}Tencent, Beijing, China\\
    \textsuperscript{\rm 3}Institute of Automation, Chinese Academy of Sciences, Beijing, China\\
    xusongcheng26@stu.pku.edu.cn,
    \{charliehao, jensenyuan, rhystian, orangexyang, kevinjkchen, byronnbai, dennisyou, simeonshang\}@tencent.com,
    guhao2022@ia.ac.cn
}

\begin{document}

\maketitle

\begin{abstract}
Evaluating the quality of synthesized speech has become a key bottleneck for modern Text-to-Speech (TTS) systems, as WER and Speaker Similarity have largely plateaued. The central challenge lies in judging higher-order expressiveness such as prosody, emotion, and naturalness.
Human listening tests are accurate but labor-intensive and expensive, limiting their scalability; MOS predictors output a single uninterpretable scalar for a single clip. Proprietary multimodal LLMs are expensive, rate-limited, and cannot be trained.
Recent dedicated speech reward models partially close this gap, yet they remain \emph{local} (limited to pointwise or pairwise judgments), \emph{rigid} in input cardinality, and \emph{biased} by candidate ordering. 
Thus, we present \textsc{Listen}, a listwise speech-quality reward model that ingests a text prompt together with a variable number of candidates and emits an interpretable analysis, fine-grained per-utterance scores, and a global ranking. 
\textsc{Listen} is built on three ideas: 
(i) \emph{Stronger}---listwise judging conditions on all candidates jointly, injecting global ranking information that pointwise and pairwise judging cannot capture, thereby avoiding the intransitive preferences that local comparisons induce; 
(ii) \emph{Broader}---a variable-cardinality model handles any number of candidates within one framework, unifying pointwise, pairwise, and listwise judging;
and (iii) \emph{Fairer}---Test-time Position Debiasing (TPD), a training-free procedure that marginalizes out position bias by averaging per-utterance scores over input permutations. 
\textsc{Listen} attains strong agreement with human judgments on scores and rankings, approaching Human Inter-Rater Consistency (Oracle) with only a 0.025 gap, while improving Ranking Spearman Correlation over Gemini-3-Pro by 46\%. It further selects higher-quality samples, and improves TTS quality as a GRPO reward. Thus, it turns speech evaluation from an opaque scalar into an interpretable, rankable, trainable and alignable reward infrastructure. An extended version is https://doi.org/10.5281/zenodo.25115395.

\end{abstract}


\section{Introduction}
Text-to-Speech (TTS) systems have advanced rapidly. Modern neural codec language models and diffusion-based vocoders \citep{dutoit1997high,kaur2023conventional,hu2026qwen3} have largely saturated first-order objective metrics such as Word Error Rate (WER) and Speaker Similarity (SpkSim). As a result, the bottleneck shifts from speech generation to evaluating higher-order expressiveness—including prosody, emotion, naturalness, and overall perceptual quality—which these metrics cannot capture. To evaluate different systems, select the best of several candidates, or provide a learning signal for reinforcement learning \citep{sutton1998reinforcement}, we therefore need a fast, reliable, and fine-grained way to judge synthesized-speech quality beyond scalar acoustic metrics.


\begin{figure}[t]
    \centering
    \includegraphics[width=0.77\columnwidth]{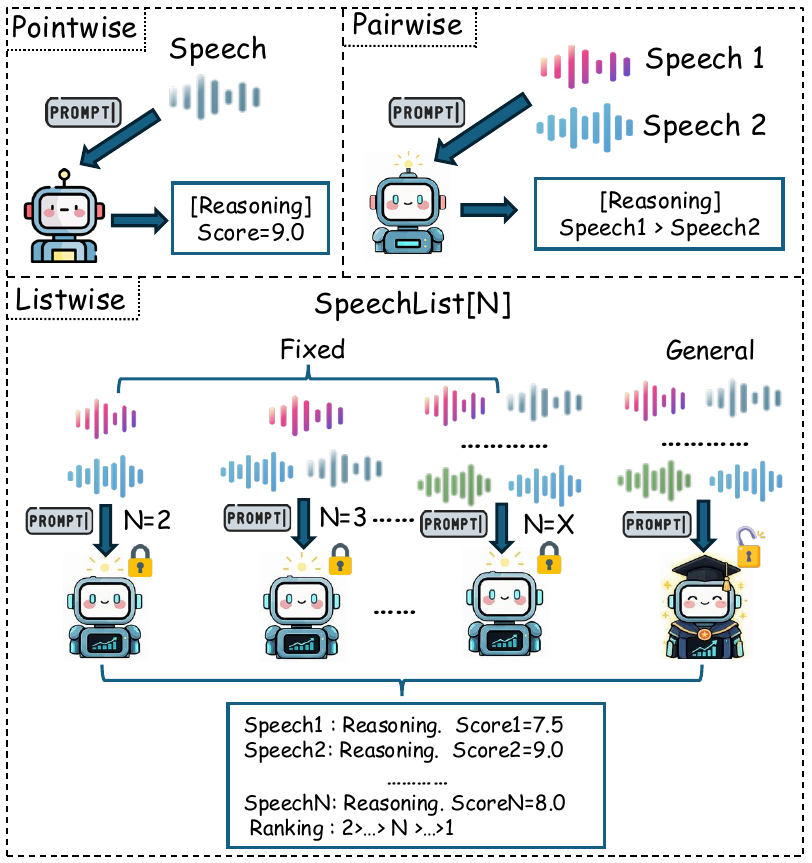}
    \caption{Overview of \textsc{Listen}. From local (Pointwise / Pairwise) to global (Listwise) speech-quality judgment.}
    \label{fig:teaser}
\end{figure}

Existing speech evaluation methods span human listening tests, Mean-Opinion-Score (MOS) predictors, proprietary multimodal LLMs, and learned reward models. Human evaluation is accurate but expensive; MOS predictors reduce speech quality to a single scalar; proprietary LLM judges remain costly, closed-source, and imperfectly aligned with human preference; and learned reward models provide trainable alternatives but still suffer from fundamental limitations. Existing methods in particular exhibit three key problems:
\begin{itemize}
    \item \textbf{Local view.} They operate \emph{pointwise} (one clip $\rightarrow$ one score) or \emph{pairwise} (two clips $\rightarrow$ a preference), never observing all samples at once, and therefore miss the global ranking information naturally used by human annotators.
    \item \textbf{Rigid cardinality.} The input format is fixed at design time (one or two clips). Comparing multiple candidates therefore requires many pairwise comparisons, which cannot guarantee a globally consistent ranking.
    \item \textbf{Position bias.} When asked to choose the better of two utterances $A$ and $B$, the same model may prefer $A$ when the input is ordered $(A,B)$ but prefer $B$ when the input is ordered $(B,A)$---revealing that it partly judges by \emph{position} rather than by the audio itself \citep{shi2025judging}.
\end{itemize}

A further, practical tension underlies all of this: \emph{listwise} ranking supervision is extremely hard to obtain, whereas the human expert preference data that does exist is overwhelmingly \emph{pairwise} \citep{furnkranz2010preference}.

We address these limitations with \textsc{Listen}. As shown in Figure \ref{fig:teaser}, it is a single reward model that listens to a prompt and a variable number of speech utterances, producing an analysis, per-utterance scores, and a global ranking. \textsc{Listen} is organized around a ``stronger, broader, fairer'' progression:
\begin{itemize}
    \item \textbf{Stronger (listwise).} We bring ranking information into the judge. Under a matched data budget, a listwise model that ingests multiple candidates outperforms a pairwise model, which in turn outperforms a pointwise model. We attribute this to global calibration of scores, isolation of quality differences under a shared prompt, avoidance of the intransitivity of independent pairwise calls, and the higher information content of a full ranking.
    \item \textbf{Broader (general cardinality).} We train one model on a mixture of cardinalities ($N\!\in\![1,8]$). This variable-cardinality model further surpasses the fixed-listwise model, because it learns a cardinality-invariant latent quality function rather than overfitting a single list length. To overcome the scarcity of listwise labels, we propose heterogeneous-supervision GRPO\citep{shao2024deepseekmath}: only the $N=1$ and $N=2$ inputs use human labels, while other cardinalities use teacher labels. Despite using human supervision only for the smallest cardinalities, the resulting improvement naturally transfers to larger candidate sets, suggesting that listwise reward modeling can effectively leverage scarce human annotations at low cost.
    \item \textbf{Fairer (position debiasing).} We propose Test-time Position Debiasing (TPD), a training-free inference strategy that removes position bias \citep{wu2025emergence} by averaging predictions over balanced input permutations, outperforming repeated self-reflection.
\end{itemize}

Finally, we close the loop between evaluation and alignment by using \textsc{Listen} as the GRPO reward to improve TTS models, yielding lower WER \citep{ali2018word}, higher GPT-score, and improved human preference without sacrificing speaker similarity. To enable RL for codec-based TTS, we implement and will open-source an RL recipe in Appendix C for Qwen3-TTS in ms-swift, extending existing LLM RL pipelines to support multi-codebook speech generation.

\noindent\textbf{Contributions.}
\begin{itemize}
\item \textbf{Listwise Speech Reward Modeling.} To our knowledge, \textsc{Listen} is the first speech-quality reward model that injects global ranking information. 

\item \textbf{General Variable-Cardinality Reward Modeling.} One model unifies $N\!\in\![1,8]$ and surpasses fixed-list models, using a heterogeneous-supervision GRPO scheme to propagate scarce pairwise preferences to any cardinality.

\item \textbf{Test-time Position Debiasing.} A training-free method that marginalizes position bias via permutation averaging, improving agreement with human judgments.

\item \textbf{Reward-driven TTS Alignment.} Using \textsc{Listen} as the GRPO reward yields consistent TTS gains, closing the evaluation--alignment loop; we release a custom GRPO framework for TTS as an additional contribution.

\end{itemize}
\begin{figure*}[t]
    \centering
    \includegraphics[width=0.86\textwidth]{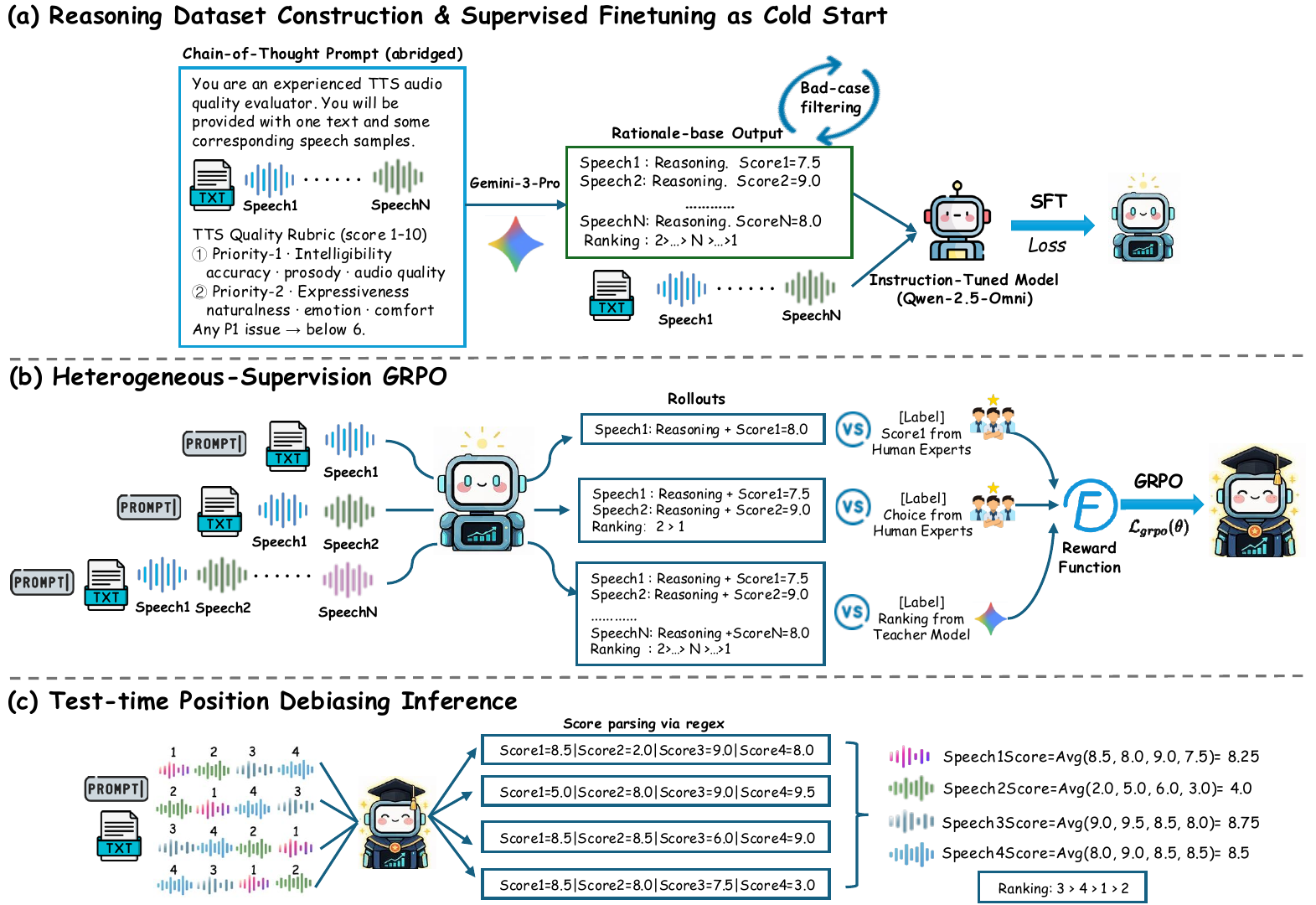}
    \caption{Pipeline Overview. The framework consists of three components: (a) Reasoning Dataset Construction and Supervised Finetuning (SFT) as Cold Start; (b) Heterogeneous-Supervision GRPO; and (c) Test-time Position Debiasing Inference.}
    \label{fig:main}
\end{figure*}
\section{Related Work}
\paragraph{Objective metrics and MOS prediction.}
Objective metrics such as PESQ and STOI require a clean reference and correlate weakly with perceived quality of synthesized speech \citep{rix2001perceptual,zezario2020stoi,leng2021mbnet,streijl2016mean,saeki2024speechbertscore}. Learning-based MOS predictors---MOSNet \citep{lo2019mosnet}, UTMOS \citep{saeki2022utmos}, NISQA \citep{mittag2021nisqa}, SpeechLMScore \citep{maiti2023speechlmscore}, and Audiobox-Aesthetics \citep{tjandra2025meta}---regress a scalar naturalness/quality score from a single clip. While useful for tracking progress, they are \emph{non-comparative}, \emph{non-interpretable}, and provide no fine-grained, actionable feedback to an upstream generator. \textsc{Listen} instead judges a \emph{set} of candidates jointly and explains its decision.

\paragraph{LLM-as-a-judge.}``LLM-as-a-judge'' paradigm \citep{gu2024survey} extends evaluation to open-ended generation. Audio-capable models---Qwen2-Audio \citep{chu2024qwen2}, Qwen2.5-Omni \citep{ahmed2025qwen}, GPT-4o-audio \citep{islam2025gpt}, Mimo-Audio \citep{zhang2025mimo}, and Gemini \citep{team2023gemini}---can in principle judge speech, but as discussed above are costly, unevenly aligned, and mostly untrainable. 

\paragraph{Dedicated speech-quality reward models.}
 ALLD \citep{chen2025audio} distills audio LLMs into \emph{descriptive} evaluators that predict an MOS and a natural-language rationale for a \emph{single} clip. SpeechJudge \citep{zhang2025speechjudge} assembles a large human-preference corpus for speech naturalness and trains a generative reward model (also on Qwen2.5-Omni, via SFT with chain-of-thought rationales followed by RL), but operates on \emph{pairwise} comparisons. WavReward \citep{ji2025wavreward} and other generative speech reward models likewise adopt pointwise or pairwise formulations. Most closely related, SpeechLLM-as-Judges \citep{wang2026speechllm} (SQ-LLM) also trains an interpretable, GRPO-optimized speech reward model from structured LLM judgments, yet evaluates only \emph{pointwise} and \emph{pairwise} (one or two clips). Concurrently, Emo-LiPO \citep{lin2026emo} applies \emph{listwise} preference optimization to TTS, but is confined to fine-grained emotion-intensity control rather than general speech-quality assessment. In short, existing general-purpose speech reward models are limited to pointwise or pairwise evaluation, while the only prior listwise work focuses on a single attribute. To the best of our knowledge, no prior method for synthesized speech quality evaluation jointly supports variable-cardinality evaluation, produces global rankings over arbitrary candidate sets, and explicitly addresses inference-time position bias. Beyond evaluation, \textsc{Listen} also serves as an effective reward model for GRPO-based TTS alignment.


\section{Problem Formulation}
Let $x$ be a text prompt and let $\mathcal{A}=\{a_1,\dots,a_N\}$ be a set of $N$ candidate utterances synthesized for $x$. A \emph{speech-quality reward model} is a function
\begin{equation}
R_\theta(x,\mathcal{A}) \;=\; \big(\,e,\; \{s_i\}_{i=1}^{N},\; \pi\,\big),
\end{equation}
where $e$ is a natural-language analysis, $s_i\in\mathbb{R}$ is a per-utterance score, and $\pi$ is a ranking (a permutation of $\{1,\dots,N\}$, ties allowed). The three classical paradigms are special cases of one function evaluated at different $N$:
\emph{pointwise} ($N\!=\!1$, absolute scoring), \emph{pairwise} ($N\!=\!2$, preference), and \emph{listwise} ($N\!\ge\!3$, ranking). This view motivates a single \emph{variable-cardinality} model rather than separate systems.


\noindent \textbf{Metrics.} We assess agreement with human judgments along two axes (higher-is-better). \emph{Score consistency}, between the predicted scores $\{s_i\}$ and the human scores, is measured with Pearson's $r$, Spearman's $\rho$, and the Intraclass Correlation Coefficient (ICC) \citep{koo2016guideline}. \emph{Ranking consistency}, between the predicted order $\pi$ and the human ranking, is measured with Kendall's $\tau$, Spearman's $\rho$, and ICC. 

\section{Data Construction: \textsc{Listen}-Data}

\textbf{Audio sources.} For each text prompt we collect utterances under two complementary regimes that span different difficulty levels. (i) Cross-system candidates: multiple TTS systems like CosyVoice2/3, IndexTTS-2, FireRedTTS, StepAudio2, MinimaxTTS \citep{du2024cosyvoice,du2024cosyvoice1,du2025cosyvoice,deng2025indextts,zhou2025indextts2,guo2024fireredtts,guo2025fireredtts,xie2025fireredtts,wu2025step,huang2025step,lin2026stepaudio,zhang2025minimax} synthesize from the same text input, producing diverse quality levels that provide clear rankings. (ii) Same-system rollouts: a single TTS system generates multiple candidates using different decoding seeds or parameters, yielding fine-grained quality differences representative of real deployment scenarios such as Best-of-N selection and GRPO where the reward model must rank the self-sampled outputs of a single policy. Mixing both regimes yields candidate sets with realistic quality differences across the full difficulty spectrum, which is essential for both meaningful ranking supervision and a reward model that transfers to real TTS alignment. \textsc{Listen}-Data contains 1.6 million samples.

\noindent \textbf{Teacher supervision.} We use Gemini-3-Pro as the teacher to annotate candidate sets. Crucially, the teacher judges along both basic dimensions---speech accuracy (mispronunciation, insertion, deletion, slurring), prosody (speaking rate, pausing, stress), and audio quality (noise, robotic timbre, tremor)---and higher-order expressiveness (naturalness, emotional appropriateness, listening comfort). Candidate order is randomly shuffled to mitigate position bias. To support both fixed-cardinality and general models, we use either fixed-cardinality prompts or a unified prompt accepting $1$-$8$ utterances. The resulting annotations serve as SFT targets, enabling one model to perform pointwise, pairwise, and listwise judging. Teacher prompts are provided in Appendix D.

\section{Method}
\textsc{Listen} is built on Qwen2.5-Omni, a multimodal backbone that natively encodes interleaved text and audio. We first describe listwise modeling (\emph{Stronger}), then general variable-cardinality reward modeling (\emph{Broader}) and heterogeneous-supervision GRPO , and finally Test-time Position Debiasing (\emph{Fairer}). The overall pipeline is illustrated in Figure \ref{fig:main}.

\subsection{Listwise and Variable-Cardinality \quad \quad Speech Reward Modeling}
\textbf{Input/output}
Given a prompt and $N$ candidate utterances, the model autoregressively generates a structured output containing (i) a brief analysis, (ii) a quality score for each candidate, and (iii) a global ranking.

\noindent\textbf{SFT Training}
We first train \textbf{\textsc{Listen}-Fixed} via SFT on teacher-distilled analyses, scores, and rankings using token-level cross-entropy. We then train a unified model, \textbf{\textsc{Listen}-General}, on mixed-cardinality data ($N\!\in\![1,8]$), combining pointwise, pairwise, and listwise supervision. 
We cap the candidate set size at 8, as smaller sets are less compatible with GRPO, while larger lead to noticeably less reliable teacher annotations.



\subsection{Heterogeneous-Supervision GRPO}
\textbf{Motivation}
Listwise rankings are costly to annotate, and almost all human expert annotations are pointwise or pairwise. We therefore ask: can scarce pointwise or pairwise human preference be propagated, via RL, to larger candidate sets?


\noindent \textbf{Reward Funciton}
As shown in Algorithm 1 in Appendix B, we build GRPO data spanning $N\!\in\![1,8]$. Each example carries a reference label $y$ whose supervision is heterogeneous: for $N\!=\!1$ and $N\!=\!2$ we use human label, while for other cardinalities we use Gemini-3-Pro's annotation. We also consider a human-only GRPO baseline using only pointwise and pairwise annotations. However, it caused the model to forget the multi-candidate reasoning learned during SFT, frequently producing malformed outputs for inputs with more than two utterances and therefore preventing reliable evaluation. We thus retain teacher-supervised listwise examples to preserve this capability. For each prompt the policy samples $G$ judgments, each containing analyses and scores $\{\hat{s}_i\}$. Because a \emph{single} general model must handle various cardinality, the reward $R$ varies with the number of utterances $N$:
\begin{equation}
r_g =
\begin{cases}
\operatorname{clip}\!\big(1-\tfrac{|y_s-\hat{s}_1|}{10},\,0,1\big), & N{=}1,\\[4pt]
\mathbf{1}\!\left[\hat{w}=y\right], & N{=}2,\\[4pt]
0.3\,\overline{\tau_b}+0.3\,\overline{\rho}+0.3\,\overline{\mathrm{ICC}}+0.1\,\mathrm{Top1}, & N{\ge}3,
\end{cases}
\label{eq:multireward}
\end{equation}
For $N{=}1$, $\hat{s}_1$ is the predicted score and $y_s$ the reference score from human experts. For $N{=}2$, $\hat{w}\!\in\!\{1,2,\mathrm{tie}\}$ is the predicted winner derived from $(\hat{s}_1,\hat{s}_2)$ and $y$ the choice from human experts. For $N{\ge}3$, the predicted scores $\{\hat{s}_i\}$ induce a ranking $\hat{\pi}$, while $\tau_b$, $\rho$ and $\mathrm{ICC}$ are respectively Kendall's $\tau_b$, Spearman's $\rho$, and ICC$(3,1)$ between the predicted and reference rank vectors \citep{hauke2011comparison}, 
and $\overline{x}\!=\!(x{+}1)/2$ maps a correlation from $[-1,1]$ to $[0,1]$. 
$\mathrm{Top1}\!\in\!\{0,1\}$ indicates whether the predicted and reference top-1 sets intersect. Malformed outputs (e.g., missing scores) receive $r_g\!=\!0$. GRPO then raises the probability of high-reward judgments and lowers that of low-reward ones via the group-relative advantage.


\subsection{Test-time Position Debiasing}

Let the ``true'' (position-free) quality of candidate $i$ be the score marginalized over orderings, $\bar{s}_i=\mathbb{E}_{\sigma}[\,s_i^{(\sigma)}\,]$, where $\sigma$ is a permutation of the input and $s_i^{(\sigma)}$ is the score the model assigns to candidate $i$ when the inputs are presented in order $\sigma$. TPD estimates this expectation by Monte Carlo: choose $K$ permutations $\sigma_1,\dots,\sigma_K$, evaluate and then average:
\begin{equation}
\hat{s}_i \;=\; \frac{1}{K}\sum_{k=1}^{K} s_i^{(\sigma_k)},\qquad \pi \;=\; \mathrm{argsort}_i\big(-\hat{s}_i\big).
\end{equation}
For example, to rank five speeches we do not present only the order $(1,2,3,4,5)$, nor repeatedly reflect and judge the same order; instead we present diverse orders such as $(2,3,1,4,5),(3,1,2,4,5),(4,1,2,3,5),(5,3,1,2,4)$ and average each candidate's five scores. We use a permutation set that balances each candidate roughly uniformly across positions. Unlike repeated self-reflection which repeats the same order and only reduces sampling variance, TPD attacks the \emph{source} of the bias---position---and requires no additional training. Algorithm1 in Appendix B gives the procedure.


\begin{table*}[t]
\centering
\setlength{\tabcolsep}{1.3mm}
\begin{tabular}{lccc@{\hskip 3mm}ccc@{\hskip 3mm}l}
\toprule
 & \multicolumn{3}{c}{\textbf{Score}} & \multicolumn{3}{c}{\textbf{Rank}} & \\
\cmidrule(lr){2-4}\cmidrule(lr){5-7}
\textbf{Model} & \textbf{Pearson}$\uparrow$ & \textbf{Spearman}$\uparrow$ & \textbf{ICC}$\uparrow$ & \textbf{Kendall}$\uparrow$ & \textbf{Spearman}$\uparrow$ & \textbf{ICC}$\uparrow$ \\
\midrule
Human Inter-Rater Consistency (Oracle) & 0.581 & 0.398 & 0.576 & 0.361 & 0.424 & 0.419  \\
\midrule
UTMOSv2 (Pointwise) & $-$0.163 &	$-$0.088 &$-$0.088 &	$-$0.052 &	$-$0.053 &	$-$0.025  \\
SpeechJudge (Pairwise) & 0.131 & 0.101 & 0.120 & 0.047 & 0.067 & 0.081 \\
Mimo-Audio-7B-Instruct (Listwise) & 0.006 &	-0.037 &	0.006 	&0.102 &	0.130 	&0.049  \\
\hdashline
Gemini-3-Pro (Pointwise) & $-$0.037 & $-$0.059 & $-$0.029 & $-$0.040 & $-$0.044 & $-$0.035  \\
Gemini-3-Pro (Pairwise) & 0.271 & 0.238 & 0.270 & 0.009 & 0.015 & 0.005  \\
\hdashline
Gemini-3-Pro (Listwise) & 0.225 & 0.198 & 0.210 & 0.183 & 0.217 & 0.213  \\
Gemini-3-Pro (Listwise w/RSR)    & 0.157 &	0.177 &	0.178 &	0.205 	&0.241 	&0.218  \\
Gemini-3-Pro (Listwise w/TPD)    & \textbf{0.417} & 0.301 & \textbf{0.402} & 0.275 & 0.327 & 0.318 \\
\midrule
\textsc{Listen} (Listwise-Fixed-SFT) & 0.301 & 0.278 & 0.276 & 0.229 & 0.272 & 0.269  \\
\textsc{Listen} (Listwise-Fixed-SFT w/RSR)    & 0.329 & 0.272 & 0.328 & 0.209 & 0.250 & 0.249 \\
\textsc{Listen} (Listwise-Fixed-SFT w/TPD)    & 0.381 & \textit{0.375} & 0.381  & 0.285 & 0.341 & 0.330 \\
\hdashline
\textsc{Listen} (Listwise-General-SFT) & 0.304 & 0.291 & 0.282 & 0.234 & 0.279 & 0.278  \\
\textsc{Listen} (Listwise-General-SFT w/RSR)    & 0.323 &	0.299 &	0.316 &	0.253 &	0.277 &	0.307   \\
\textsc{Listen} (Listwise-General-SFT w/TPD)    & 0.367 & 0.344 & 0.364 & \textit{0.297} & \textit{0.362} & \textit{0.359} \\
\hdashline
\textsc{Listen} (Listwise-General-SFT+GRPO) & 0.317 & 0.306 & 0.317 & 0.260 & 0.317 & 0.307 \\
\textsc{Listen} (Listwise-General-SFT+GRPO w/RSR)    & 0.336 	&0.317 	&0.344 &	0.285 	&0.328 &	0.324   \\
\textsc{Listen} (Listwise-General-SFT+GRPO w/TPD) & \textit{0.397} & \textbf{0.378} & \textit{0.397}& \textbf{0.321} & \textbf{0.390} & \textbf{0.394} \\
\bottomrule
\end{tabular}
\caption{Agreement with human judgments and the effect of TPD. Best and second-best results are shown in \textbf{bold} and \textit{italic}.}
\label{tab:main}
\end{table*}

\subsection{TTS Model Alignment with \textsc{Listen}}
As \textsc{Listen} produces a listwise, human-aligned quality signal over a set of candidate utterances, it is a natural fit as the reward in GRPO alignment of a TTS policy. For each prompt $x$, the TTS policy $\pi_\phi$ rolls out $G$ candidate speeches $\{a_1,\dots,a_G\}$ (mostly $G{=}8$). These $G$ utterances with $x$ are then handed to \textsc{Listen} as one input, and \textsc{Listen} produces per-utterance scores $\{\hat{s}_1,\dots,\hat{s}_G\}$ in a single forward pass, so all candidates for the same prompt are judged jointly and on a shared scale. Finally we wrap the scoring with TPD to remove residual position bias in the reward.

Following GRPO, the scalar reward $r_g\!=\!\hat{s}_g$ of each rollout is converted into a group-relative advantage
\begin{equation}
\hat{A}_g \;=\; \frac{r_g - \mathrm{mean}(\{r_{g'}\}_{g'=1}^{G})}{\mathrm{std}(\{r_{g'}\}_{g'=1}^{G})}.
\end{equation}
The TTS policy is optimized with the standard PPO-clipped GRPO objective plus a KL penalty to a frozen reference policy. Intuitively, the update increases the probability of high-reward utterances while suppressing low-reward ones, gradually shifting the policy toward outputs preferred by \textsc{Listen} and, by proxy, human listeners. Unlike scalar rewards such as WER or SpkSim, \textsc{Listen} provides a holistic signal covering both basic speech quality (e.g., mispronunciation, insertion/deletion, unstable prosody, and audio artifacts) and higher-order expressiveness, making it sufficient as a standalone reward. It can also be combined with WER and SpkSim to further reinforce intelligibility and speaker fidelity, yielding the best downstream performance.


To enable RL for codec-based TTS, we implement a Qwen3-TTS \citep{hu2026qwen3} recipe for the ms-swift framework. Existing RL toolkits target text generation and are incompatible with Qwen3-TTS's multi-codebook decoder \citep{xu2025qwen3}. Our implementation (i) treats the autoregressive codebook-0 channel as the trainable policy while fixing the remaining codebooks and recomputing token log-probabilities with teacher forcing; (ii) rolls out $G$ candidate utterances per prompt and synthesizes waveforms; and (iii) maps \textsc{Listen} rewards to codec-token sequences and normalizes them into group-relative advantages. The recipe will be merged into ms-swift and released as open source.



\section{Experiments and Analysis}
\subsection{Setup}
\textbf{Training Details.} We implement training with ms-swift \cite{zhao2025swift}. SFT uses full-parameter fine-tuning on 8 NVIDIA H20 GPUs for 3 epochs with AdamW (learning rate $1\times10^{-5}$, weight decay 0.1, cosine decay with 5\% warm-up). GRPO is trained for 1 epoch on 4--8 NVIDIA H20 GPUs using the same learning rate schedule. All experiments use bfloat16 precision with DeepSpeed ZeRO-2 \citep{rasley2020deepspeed}. During GRPO, each prompt generates $N{=}8$ candidate responses (temperature $1.0$, top-$p$ $0.99$, top-$k$ $50$).

\noindent\textbf{Test-Set Annotation Protocol. }\label{sec:annotation}
(i) \textbf{Annotators.} We recruited 10 annotators, including 5 professional voice actors and 5 trained broadcasters. Each sample was independently rated by at least four annotators. (ii) \textbf{Protocol.} Annotators followed detailed guidelines consistent with the teacher prompts shown in Appendix D, covering both basic speech quality and higher-order expressiveness. (iii) \textbf{Procedure.} The final score of each sample was obtained by averaging the ratings from the four annotators. (iv) \textbf{Inter-Annotator Agreement.} Human judgements are inherently subjective, making perfect agreement unrealistic. Consistent with our observations and prior work like GSRM \citep{shen2026gsrm}, inter-annotator agreement \citep{artstein2017inter} for this task is typically around 0.4, although the exact value depends on annotator expertise, training and the evaluation protocol \citep{cooper2024review}.

\begin{table*}[h]
\centering
\small
\setlength{\tabcolsep}{1.3mm}
\begin{tabular}{llccc@{\hskip 4mm}ccc}
\toprule
& & \multicolumn{3}{c}{\textbf{Seed-TTS-Eval (zh)}} & \multicolumn{3}{c}{\textbf{Seed-TTS-Eval (zh-hard)}} \\
\cmidrule(lr){3-5}\cmidrule(lr){6-8}
\textbf{Source} & \textbf{Speech} & 
\textbf{CER(\%)}$\downarrow$ & 
\textbf{SpkSim}$\uparrow$ & 
\textbf{GPT-Eval}$\uparrow$ & 
\textbf{CER(\%)}$\downarrow$ & 
\textbf{SpkSim}$\uparrow$ & 
\textbf{GPT-Eval}$\uparrow$ \\
\midrule

\multirow{5}{*}{Rollout}
& Speech A & 0.96 & 0.772 & 7.523 & 6.48 & 0.763 & 6.060 \\
& Speech B & 0.93 & 0.772 & 7.479 & 6.34 & 0.764 & 5.963 \\
& Speech C & 0.96 & 0.772 & 7.478 & 6.35 & 0.764 & 5.998 \\
& Speech D & 1.00 & 0.772 & 7.474 & 6.14 & \textbf{0.765} & 6.000 \\
& Speech E & 0.88 & 0.773 & 7.489 & 5.33 & 0.763 & 6.163 \\

\midrule

\multirow{6}{*}{Best-of-$2$}
& Speech A/B $+$ Random 
& 0.95 & 0.772 & 7.501 & 6.41 & 0.763 & 6.011 \\
& Speech A/B $+$ Gemini-3-Pro
& 0.92 & 0.773 & 7.817 & 6.34 & 0.764 & 6.251 \\
& Speech A/B $+$ \textsc{Listen}
& 0.87 & \textbf{0.774} & 7.877 & 6.27 & 0.764 & 6.375 \\

\cdashline{2-8}

& Speech A/E $+$ Random
& 0.92 & 0.773 & 7.506 & 5.91 & 0.763 & 6.111 \\
& Speech A/E $+$ Gemini-3-Pro
& 0.89 & 0.772 & 7.804 & 5.67 & 0.763 & 6.211 \\
& Speech A/E $+$ \textsc{Listen}
& 0.87 & \textbf{0.774} & 7.854 & 5.44 & \textbf{0.765} & 6.390 \\

\midrule

\multirow{4}{*}{Best-of-$5$}
& Speech A/B/C/D/E $+$ Random
& 0.95 & 0.772 & 7.489 & 6.13 & 0.764 & 6.037 \\
& Speech A/B/C/D/E $+$ Gemini-3-Pro
& 0.92 & 0.771 & 7.781 & 6.02 & 0.760 & 6.243 \\
& Speech A/B/C/D/E $+$ \textsc{Listen}
& 0.93 & 0.771 & 7.793 & 5.53 & 0.761 & 6.351 \\
& Speech A/B/C/D/E $+$ \textsc{Listen} w/TPD
& \textbf{0.82} & 0.772 & \textbf{7.890} & \textbf{5.23} & 0.763 & \textbf{6.414} \\

\bottomrule
\end{tabular}

\caption{High-quality sample selection on Seed-TTS-Eval. Best results are in \textbf{bold}.}
\label{tab:select}
\end{table*}

\subsection{Human Preference Alignment (Main Result)}

\noindent\textbf{Test set.}
We construct a human-annotated test set of 800 samples, each consisting of a text prompt and $n$ candidate utterances ($n\!\in\![1,8]$, 100 samples per cardinality). The 10 annotators are randomly split into two groups of five: one provides the human labels, while the other provides the \emph{Human Inter-Rater Consistency (Oracle)}, which serves as an upper bound on achievable human agreement. Since single-candidate samples ($n{=}1$) admit no ranking, they are excluded from ranking-correlation evaluation.

\noindent\textbf{Evaluation protocol.}
Each model is evaluated using the inference mode matching its design. \emph{Pointwise} scores each candidate independently. \emph{Pairwise} compares two candidates at a time; for a sample with $n\!\ge\!3$ candidates, we perform multiple comparisons and average the scores. For example, given four candidates $A,B,C,D$, we form $A/B$, $A/C$, and $A/D$, so ufter a series of uniform scaling operations shown in Appendix E, $A$'s score is averaged over its three comparisons, while $B$, $C$, and $D$ use their corresponding comparison scores. Listwise Model jointly evaluate all $n$ candidates and output both scores and a ranking; the former uses separate models for different cardinalities, whereas the latter uses one single variable-cardinality model. Since practical applications often require comparing more than two candidates (e.g., GRPO rollouts), we should evaluate pointwise and pairwise models under multi-candidate setting. Pairwise models therefore require multiple comparisons, whereas our listwise model ranks all candidates directly. All results are averaged over three runs with different random seeds.

\noindent\textbf{Position debiasing.}
We compare listwise inference with one equal-budget strategy. Repeated Self-Reflection (RSR) \citep{liu2024self} performs repeated inference on the same candidate order and averages the resulting scores, reducing decoding randomness while leaving position bias unchanged. In contrast, TPD performs inference on $K$ balanced input permutations and averages each candidate's scores across permutations, thereby marginalizing position dependence. 

\noindent\textbf{Results.}
As shown in Table~\ref{tab:main}, \textsc{Listen} (Listwise-General-SFT+GRPO) achieves the strongest agreement among all trainable and prompted judges without TPD, improving Kendall ranking correlation over Gemini-3-Pro by 11\%. Within the \textsc{Listen} family, the general model consistently outperforms the fixed-cardinality model, while heterogeneous-supervision GRPO further improves over SFT despite relying on human preference labels only at low cardinalities, suggesting that these preferences calibrate the shared quality function while teacher-generated listwise supervision provides broader coverage across cardinalities. Applying TPD consistently yields substantial gains for all listwise judges and clearly outperforms RSR under the same inference budget. With TPD, \textsc{Listen} (Listwise-General-SFT+GRPO) further approaches Human Inter-Rater Consistency (Oracle), reducing the remaining gap to only 2.5\% on the ICC metric.

\begin{table*}[t]
\centering
\small
\setlength{\tabcolsep}{1.5mm}
\begin{tabular}{lc@{\hskip 2mm}ccc@{\hskip 4mm}ccc}
\toprule
\multirow{2}{*}{\textbf{Backbone}} & \multirow{2}{*}{\textbf{Reward Model}} & \multicolumn{6}{c}{\textbf{Seed TTS Eval}} \\
\cmidrule(lr){3-8}
 & & \multicolumn{3}{c}{\textbf{zh}} & \multicolumn{3}{c}{\textbf{zh\_hard}} \\
\cmidrule(lr){3-5}\cmidrule(lr){6-8}
 & & \textbf{CER(\%)}$\downarrow$ & \textbf{SpkSim}$\uparrow$ & \textbf{GPT-Eval}$\uparrow$ & \textbf{CER(\%)}$\downarrow$ & \textbf{SpkSim}$\uparrow$ & \textbf{GPT-Eval}$\uparrow$ \\
\midrule
\multirow{8}{*}{Qwen3-TTS}
 & None                         & 1.110 & 0.804 & 9.128 & 7.620 & 0.774 & 8.115 \\
 & CER                          & 0.920 & 0.802 & 9.143 & 7.210 & 0.774 & 8.136 \\
 & SpkSim                       & 0.900 & \textbf{0.824} & 9.130 & 7.830 & \textbf{0.798} & 8.123 \\
 & CER+SpkSim                 & 0.870 & 0.820 & 9.154 & 6.660 & 0.790 & 8.170 \\
 & Gemini-3-Pro                 & 0.890 & 0.798 & 9.133 & 7.490 & 0.768 & 8.179 \\
\cdashline{2-8}
 & Listen (Fixed)        & 0.880 & 0.803 & 9.142 & 7.090 & 0.773 & 8.169 \\
 & Listen (General)      & 0.870 & 0.800 & 9.155 & 6.600 & 0.772 & 8.183 \\
 & Listen (General)+CER+SpkSim & \textbf{0.860} & 0.815 & \textbf{9.156} & \textbf{5.820} & 0.776 & \textbf{8.244} \\
\bottomrule
\end{tabular}
\caption{Performance comparison of Qwen3-TTS after GRPO training with different reward models. Best results are in \textbf{bold}.}
\label{tab:grpo}
\end{table*}

\noindent \textbf{Why listwise is stronger?}
Pairwise and pointwise judgments are \emph{local}, whereas listwise judging observes all candidates jointly. This offers four advantages: \emph{(i) Global calibration:} scores are normalized across candidates, reducing scale drift. \emph{(ii) Difference isolation:} shared prompt, target text, and speaker context focus comparisons on quality differences. \emph{(iii) Transitivity:} a global ranking avoids cyclic preferences from independent pairwise judgments. \emph{(iv) Richer supervision:} a ranking over $N$ candidates provides up to $\log_2 N!$ bits of supervision, versus $1$ bit for a pairwise comparison.

\noindent \textbf{Why general is even better?}
Training across cardinalities acts as data augmentation and multi-task regularization \citep{evgeniou2004regularized}. Pointwise examples teach \emph{absolute} calibration; listwise examples teach \emph{relative} ordering; the shared representation benefits from both. Rather than memorizing format-specific cues (including length-specific position patterns), the model is pushed toward a single \emph{cardinality-invariant latent quality function} $q(x,a)$ from which scores and rankings at any $N$ can be read off. This both improves generalization and makes the model more robust to ordering, since no single list length dominates training.

\noindent\textbf{Why TPD outperforms RSR at equal cost?}
The difference is not empirical coincidence but follows from a simple bias--variance decomposition \citep{lutkepohl2010variance}. Let \(s_i^{(\sigma)} = q_i + b(\mathrm{pos}_{\sigma}(i)) + \varepsilon_i^{(\sigma)}\), where $q_i$ is the position-independent quality, $b(\cdot)$ is systematic position bias, and $\varepsilon_i^{(\sigma)}$ is zero-mean decoding noise. RSR fixes the input order $\sigma$ and averages over repeated reasoning, reducing only the variance term ($O(1/\sqrt{K})$) while leaving the bias unchanged; the estimate therefore converges to $q_i+b(\mathrm{pos}_{\sigma}(i))$, and repeated self-reflection may even reinforce early biased judgments leading to slight degradations in some correlation metrics. In contrast, TPD averages over balanced permutations:
\begin{equation}
\hat{s}_i=q_i+\frac1K\sum_k b(\mathrm{pos}_{\sigma_k}(i))
+\frac1K\sum_k\varepsilon_i^{(\sigma_k)} .
\end{equation}
Because each candidate occupies every position approximately equally, the bias term converges to a shared constant that cancels in ranking, while the variance still decreases with $K$. Thus, under the same inference budget, RSR suppresses variance only, whereas TPD removes both systematic bias and variance, explaining the consistent gains in Table~\ref{tab:main}.

\begin{figure}[h]
    \centering
    \includegraphics[width=0.8\columnwidth]{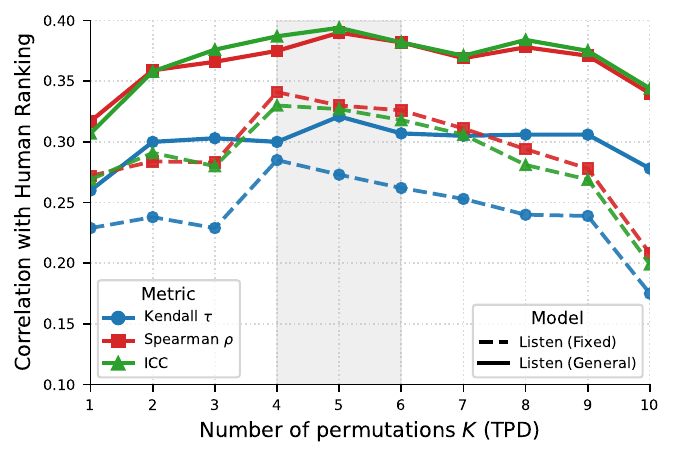}
    \caption{Effect of the number of permutations $K$ in TPD.}
    \label{fig:tpd-scan}
\end{figure}

\noindent\textbf{How many orders to average?}
Since TPD scales linearly with the number of permutations $K$, we seek the smallest $K$ that effectively removes position bias. Figure \ref{fig:tpd-scan} shows that performance rises rapidly from $K{=}1$ and saturates around $K\!\in\![4,6]$. This matches the above analysis: for our maximum list size ($N\le8$), four to six balanced permutations already provide near-uniform position coverage, making the residual position bias negligible, after which further averaging mainly reduces decoding variance at the slower $O(1/\sqrt{K})$ rate. We therefore adopt $K\!\in\![4,6]$ as the default knee point \citep{deb2011understanding}, balancing effectiveness and inference cost.

\noindent\textbf{Why debias at test time rather than during training?}
TPD is entirely training-free and can apply equally to trainable and black-box judges. It removes position bias at inference without modifying the model. An alternative is to debias the SFT data beforehand by scanning for order-dependent label bias. Yet, we found this less effective as shown in Appendix A. First, models trained on debiased data still exhibit noticeable position sensitivity, suggesting that the bias stems not only from the labels but also from the backbone's sequence-encoding inductive bias. Second, it is no cheaper: debiasing the training set requires multiple inference passes, resulting in a cost comparable to TPD. By contrast, TPD removes position bias more effectively while leaving the computation at inference, allowing practitioners to flexibly choose $K$ according to the desired accuracy--efficiency trade-off.


\subsection{High-Quality Sample Selection}
We evaluate whether \textsc{Listen} can reliably identify higher-quality TTS samples. Given five rollouts (SpeechA--E) generated by one TTS model under different random seeds, \textsc{Listen} selects the best candidate from each group, and we evaluate the selected utterances on Seed-TTS-Eval \citep{anastassiou2024seed} using CER, SpkSim \citep{li2017deep}, and GPT-Eval \citep{achiam2023gpt}. We have evaluated all cardinalities $N\in[2,8]$. Table~\ref{tab:select} reports representative pairwise ($N{=}2$, A/B and A/E) and listwise ($N{=}5$, A--E) settings, where $N{=}5$ is chosen as a representative case. Compared with raw rollouts and random selection, \textsc{Listen} consistently reduces CER and improves GPT-Eval without sacrificing SpkSim, demonstrating stronger selection capability. The full-list selector \textsc{Listen} with TPD achieves the best overall performance, validating the benefits of listwise ranking and position debiasing while motivating downstream GRPO alignment.

\subsection{Improving TTS with \textsc{Listen}-Guided GRPO}
We integrate \textsc{Listen} as a reward model in GRPO to improve Qwen3-TTS using our TTS-GRPO framework. We compare scalar rewards (CER, SpkSim, and their combination), Gemini-3-Pro reward, and \textsc{Listen} (Fixed / General variants, alone or combined with CER+SpkSim). Results on Seed-TTS-Eval are shown in Table~\ref{tab:grpo}.
\textsc{Listen}-guided GRPO consistently improves the base TTS model. Using \textsc{Listen} as the reward further outperforms all baselines including Gemini-3-Pro, demonstrating that the proposed trainable human-aligned judge provides a stronger optimization signal. Moreover, combining \textsc{Listen} (General) with CER+SpkSim achieves the best overall performance, indicating that holistic preference signals complement targeted acoustic metrics.

We also observe a trade-off between expressiveness and SpkSim. \textsc{Listen}-guided GRPO significantly enhances expressive quality, but may slightly reduce SpkSim compared with direct SpkSim optimization. This is likely because improving expressiveness can encourage stronger vocal variations (e.g., stylized or breathy expressions) that deviate from the original speaker identity. Therefore, combining \textsc{Listen} with SpkSim provides an effective way to balance expressiveness and speaker consistency.
\section{Conclusion}
Our work shows that speech quality evaluation benefits fundamentally from moving beyond local judgment toward listwise reasoning. \textsc{Listen} demonstrates that jointly evaluating multiple candidate utterances produces more reliable and human-aligned rewards than conventional pointwise or pairwise approaches. By combining listwise reasoning, variable-cardinality modeling, heterogeneous-supervision GRPO, and training-free Test-time Position Debiasing, it provides a unified and scalable reward model that supports arbitrary candidate set sizes while remaining robust to ordering bias. Extensive experiments show that these design choices substantially improve agreement with human judgments, enable higher-quality candidate selection, and translate into consistent measurable gains when optimizing TTS models through reinforcement learning. More broadly, we view listwise reward modeling as a promising direction for speech generation, where evaluation evolves from a passive metric into an active component of optimization. Future work will investigate cardinality extrapolation, enabling models trained on only a subset of candidate set sizes to generalize to unseen cardinalities, ultimately moving toward truly scalable and broadly applicable listwise reward modeling.



%


\bibliography{aaai2027}

\clearpage

\appendix
\section{Debiasing before SFT versus TPD}
The main paper applies Test-time Position Debiasing (TPD) after training rather than attempting to remove all position effects from the SFT data beforehand. To substantiate this choice, we construct a position-cleaned SFT set of equal size and compare it with the original SFT training set under the same backbone, optimization schedule, and evaluation protocol.

\paragraph{Cleaning protocol for $N{=}2$.}
For each two-audio example, we query the teacher twice: once with the original order and once after swapping the two audios. We align the two outputs by audio identity, not by input position. If the teacher selects the same position after the swap rather than the same audio, the example is position-dependent and is removed from the cleaned SFT set.

\paragraph{Cleaning protocol for $N{>}2$.}
For an example containing $N$ audios, we create $N$ shuffled input orders and query the teacher on all of them. We map every output back to audio identities, average each audio's score over the $N$ evaluations, and use these averaged scores to obtain the highest-confidence consensus ranking. We then compute the rank correlation between each of the $N$ teacher rankings and this consensus ranking, and retain the output with the highest correlation as the SFT target. Thus, the cleaned set keeps the teacher judgment that is most consistent with the position-marginalized consensus while removing unstable order-dependent targets.

\paragraph{Quantitative comparison.}
Table~\ref{tab:train-debias} compares the original SFT model and the model trained on the cleaned SFT data, both with and without TPD at inference. All metrics are higher-is-better. Since cleaning before SFT and applying TPD after training are two parallel alternatives for removing position bias, our primary comparison is between \textsc{Listen} (Listwise-Fixed-SFT) with TPD and \textsc{Listen} (Listwise-Fixed-Clean+SFT) without TPD; we retain the fourth row (Clean+SFT with TPD) only to further demonstrate the broad effectiveness of TPD. Cleaning before SFT alone does not eliminate position sensitivity: the cleaned-SFT model remains substantially below the original SFT model on the reported test metrics.

\begin{table*}[t]
\centering
\setlength{\tabcolsep}{1.3mm}
\begin{tabular}{llccc@{\hskip 3mm}ccc}
\toprule
\multicolumn{2}{c}{\textbf{Model}} & \multicolumn{3}{c}{\textbf{Score}} & \multicolumn{3}{c}{\textbf{Rank}} \\
\cmidrule(lr){3-5}\cmidrule(lr){6-8}
\textbf{Training} & \textbf{Inference} & \textbf{Pearson}$\uparrow$ & \textbf{Spearman}$\uparrow$ & \textbf{ICC}$\uparrow$ & \textbf{Kendall}$\uparrow$ & \textbf{Spearman}$\uparrow$ & \textbf{ICC}$\uparrow$ \\
\midrule
\textsc{Listen} (Listwise-Fixed-SFT) & w/o TPD & 0.301 & 0.278 & 0.276 & 0.229 & 0.272 & 0.269 \\
\textsc{Listen} (Listwise-Fixed-SFT) & w/ TPD & 0.381 & 0.375 & 0.381 & 0.285 & 0.341 & 0.330 \\
\midrule
\textsc{Listen} (Listwise-Fixed-Clean+SFT) & w/o TPD & 0.170 & 0.158 & 0.155 & 0.169 & 0.209 & 0.206 \\
\textsc{Listen} (Listwise-Fixed-Clean+SFT) & w/ TPD & 0.302 & 0.274 & 0.297 & 0.254 & 0.313 & 0.305 \\
\bottomrule
\end{tabular}
\caption{Quantitative comparison of SFT data cleaning and test-time position debiasing. The Clean+SFT model is trained on targets produced by the permutation-based cleaning protocol described above.}
\label{tab:train-debias}
\end{table*}

\paragraph{Interpretation.}
At equal inference-time conditions, TPD is more effective and more flexible than cleaning before SFT alone. Cleaning reduces order-dependent supervision noise, but it cannot guarantee position-invariant behavior because position sensitivity can also arise from the backbone's sequence encoding and the decoding process. TPD directly averages over the source of the bias when the final decision is made, and its cost can be adjusted through $K$ without retraining the model.

\section{Algorithms for \textsc{Listen}}
This section presents the two algorithms used to construct \textsc{Listen}: Algorithm~\ref{alg:grpo} shows how \textsc{Listen} is trained via heterogeneous-supervision GRPO, and Algorithm~\ref{alg:TPD} shows how position bias is removed at test time via TPD. \textsc{Listen} is then used as the reward model to drive TTS training via GRPO, as described in the following section.

\begin{algorithm}[h]
\caption{Heterogeneous-Supervision GRPO for \textsc{Listen}}
\label{alg:grpo}
\textbf{Input}: policy $\pi_\theta$, prompts with candidate sets of mixed $N$, human pairwise labels $\mathcal{H}$, teacher $T$, group size $G$\\
\textbf{Output}: updated policy $\pi_\theta$
\begin{algorithmic}[1]
\WHILE{not converged}
\STATE Sample a batch of prompts $(x,\mathcal{A})$ with $N=|\mathcal{A}|$
\STATE Reference label $y \leftarrow \mathcal{H}$ if $N{=}1,2$ else $T(x,\mathcal{A})$
\FOR{$g=1$ \TO $G$}
\STATE Sample judgement $J_g=(\{e_i,\hat{s}_i\},\,\hat{w}\text{ or }\hat{\pi})\sim\pi_\theta(x,\mathcal{A})$
\STATE $r_g \leftarrow R(J_g, y; N)$ \quad // cardinality-aware reward, Eq.(2)
\ENDFOR
\STATE Compute group-relative advantages $\hat{A}_g$
\STATE Update $\theta$ with the GRPO objective (clipped, KL-regularized)
\ENDWHILE
\STATE \textbf{return} $\pi_\theta$
\end{algorithmic}
\end{algorithm}

\begin{algorithm}[tb]
\caption{Test-time Position Debiasing (TPD)}
\label{alg:TPD}
\textbf{Input}: judge $R_\theta$, prompt $x$, candidates $\mathcal{A}$, \#permutations $K$\\
\textbf{Output}: position-debiased ranking $\pi$
\begin{algorithmic}[1]
\STATE $\{\sigma_k\}_{k=1}^{K} \leftarrow$ balanced permutations of $\mathcal{A}$
\FOR{$k=1$ \TO $K$}
\STATE $(\cdot,\{s_i^{(\sigma_k)}\},\cdot) \leftarrow R_\theta(x,\sigma_k(\mathcal{A}))$
\ENDFOR
\STATE $\hat{s}_i \leftarrow \frac{1}{K}\sum_k s_i^{(\sigma_k)}$ for all $i$
\STATE \textbf{return} $\pi \leftarrow \mathrm{argsort}_i(-\hat{s}_i)$
\end{algorithmic}
\end{algorithm}

\section{Custom GRPO Framework for TTS (Using \textsc{Listen} as Reward Model)}
This appendix presents our GRPO training recipe for fine-tuning the Qwen3-TTS backbone using \textsc{Listen} as the reward model. Building upon existing GRPO recipes such as ms-swift, which are designed for text-based LLMs with a plain-text generate loop, we adapt and re-implement the GRPO pipeline for Qwen3-TTS, a multi-codebook discrete speech model with a purpose-built decoder, by integrating its native generation process. The overall procedure is shown in Algorithm~\ref{alg:tts-grpo}, followed by details for each stage.

\begin{algorithm}[h]
\caption{GRPO for Qwen3-TTS with \textsc{Listen} Reward}
\label{alg:tts-grpo}
\textbf{Input}: TTS policy $\pi_\theta^{\text{TTS}}$, prompt set $\mathcal{X}$, reward model $R_\phi$ (\textsc{Listen}), group size $G$, reference policy $\pi_{\text{ref}}$\\
\textbf{Output}: updated TTS policy $\pi_\theta^{\text{TTS}}$
\begin{algorithmic}[1]
\WHILE{not converged}
\STATE Sample a batch of prompts $\{x_b\}_{b=1}^{B}$ from $\mathcal{X}$
\FOR{$b = 1$ \TO $B$}
\STATE Sample $G$ candidate utterances $\{\hat{w}_{b,g}\}_{g=1}^{G} \sim \pi_\theta^{\text{TTS}}(x_b)$
\STATE Decode each $\hat{w}_{b,g}$ to waveform (exclude in-context reference prefix)
\ENDFOR
\FOR{$b = 1$ \TO $B$}
\STATE Rewards $\{r_{b,g}\}_{g=1}^{G} \leftarrow R_\phi(x_b, \{\hat{w}_{b,g}\})$ \quad // \textsc{Listen} scores candidates
\ENDFOR
\STATE Compute group-relative advantages $\hat{A}_{b,g}$ (mean $0$, unit variance per group)
\STATE Recompute log-probabilities $\log \pi_\theta^{\text{TTS}}(\hat{w}_{b,g} \mid x_b)$ via teacher-forced forward
\STATE Update $\theta$ with clipped GRPO objective $+\,\lambda_{\text{KL}} D_{\text{KL}}(\pi_\theta \| \pi_{\text{ref}})$
\ENDWHILE
\STATE \textbf{return} $\pi_\theta^{\text{TTS}}$
\end{algorithmic}
\end{algorithm}

\paragraph{Policy definition and log-probability recomputation.}
We treat codebook-0 of the talker---the autoregressive, content-bearing channel---as the trainable policy $\pi_\theta^{\text{TTS}}$, and keep the parallel sub-codebooks (produced by the code predictor) fixed at their sampled values (they receive no policy gradient). To obtain the per-token log-probabilities needed for the loss, we patch a lightweight hook onto the native \texttt{generate} call that captures the talker prompt embeddings, attention mask, trailing-text hidden states, and the TTS pad embedding. We then run a single teacher-forced forward through the talker transformer and the codebook-0 output head to recompute the log-probabilities of the actually-sampled tokens, taking care of the one-step time shift among the text channel, the codec-0 channel, and the sub-codebook channels.

\paragraph{Rollout sampling and reward routing.}
For each prompt $x_b$ we sample $G$ candidate utterances in a single batched \texttt{generate} call (effective batch size $B{\times}G$, kept in prompt-major order so each prompt's group is contiguous). Each rollout is decoded to a waveform; crucially, we decode only the newly-sampled codes (excluding the in-context reference prefix) so that listening-based rewards from \textsc{Listen} are not polluted by the reference audio. \textsc{Listen} then scores each group of candidates and produces per-utterance rewards $r_{b,g}$, which we route back onto the corresponding codebook-0 token sequences.

\paragraph{Advantage estimation and objective.}
Within each prompt's $G$ rollouts, rewards are group-normalized (mean $0$, unit variance) to form group-relative advantages $\hat{A}_{b,g}$. These are optimized with the standard PPO-clipped GRPO objective together with a KL penalty toward a frozen reference policy $\pi_{\text{ref}}$.

\paragraph{Memory and distributed engineering.}
Holding $B{\times}G$ teacher-forced backward graphs simultaneously exhausts device memory, so we run \texttt{backward} incrementally per rollout and free each graph immediately; all but the final per-step \texttt{backward} are wrapped in \texttt{no\_sync} so only one gradient all-reduce fires per optimizer step, drastically reducing DDP traffic. We use a manual \texttt{DistributedSampler} (rather than re-sharding inside \texttt{accelerate.prepare}) with explicit optimizer-step accounting so that the epoch boundary and learning-rate schedule match the analytical \texttt{steps\_per\_epoch}. Finally, we support full checkpoint resume, persisting and restoring model weights, optimizer and scheduler state, RNG state, and the global step (with graceful degradation and learning-rate fast-forwarding for legacy weight-only checkpoints).

\section{Teacher Prompts for \textsc{Listen}-Data}
We provide the two teacher (Gemini-3-Pro) judging prompts used to build \textsc{Listen}-Data. Listing~\ref{lst:general} is the \emph{cardinality-agnostic} prompt used to train the general model; Listing~\ref{lst:fixed} is the \emph{fixed-cardinality} prompt used to train the fixed model (shown for $N{=}8$; the $N{=}5$ and other variants are identical up to the number of audios). Both share the same expert role, task description, scoring rubric, and core quality dimensions; only the number of judged audios and the output template differ.

\captionof{listing}{Cardinality-agnostic prompt for teacher.}
\label{lst:general}
\begin{tcolorbox}[
  colback=white,
  colframe=black,
  coltitle=white,
  colbacktitle=black,
  fonttitle=\bfseries\small,
  title={Cardinality-agnostic prompt for teacher (general model)},
  breakable,
  left=4pt, right=4pt, top=2pt, bottom=2pt,
]

\noindent\textbf{You are an experienced TTS audio-quality review expert. The review criteria are based on subjective human listening perception, not machine detection. I will provide you with one text passage and several audio clips synthesized from that text.}

\vspace{2pt}
\noindent\textbf{Your task is:} Imagine you are listening to these audio clips separately, and like a human judge, carefully, fairly, and with restraint, determine whether there are real problems in the audio, and finally give each audio a score (1--10 points, accurate to 0.5 points).

\vspace{4pt}
\noindent\textbf{I. Detailed Scoring Rubric}\\[2pt]
Scoring range: 0--10 points, resolution 0.5. Unless the clips are truly indistinguishable in listening, strive to give at least a 0.5-point gap; identical scores should be rare.\\[1pt]
\textbf{Score bands:}
\begin{itemize}[nosep,leftmargin=1.5em]
  \item[\textbullet] \textbf{9--10 (Excellent):} perfect or nearly flawless; a benchmark for high-quality TTS.
  \item[\textbullet] \textbf{8--8.5 (Good):} slight noticeable minor issues that do not affect overall experience; some aspects stand out.
  \item[\textbullet] \textbf{7--7.5 (Acceptable):} acceptable minor issues; overall quality is passable.
  \item[\textbullet] \textbf{6--6.5 (Passing line):} just meets the minimum acceptable standard, with clear room for improvement.
  \item[\textbullet] \textbf{<6 (Failing):} obvious or unacceptable quality problems affecting normal listening.
\end{itemize}
\textbf{Scoring baseline:} 6 is the passing line (basically usable, but with much room to improve); above 6 indicates good quality (higher is better); below 6 indicates poor quality with unacceptable problems.

\vspace{2pt}
\noindent\textbf{II. Core Quality Dimensions (ordered by priority)}\\[2pt]
\textbf{First priority -- Basic intelligibility (any problem directly leads to <6):}\\[1pt]
If any of the following occurs, assign below 6 points directly:
\begin{itemize}[nosep,leftmargin=1.5em]
  \item[\textbullet] \textbf{1. Content accuracy errors:} misread characters/words (wrong pronunciation); omission (skipping text); addition (adding content not in the source); severe mumbling/blurring that makes content inaudible.
  \item[\textbullet] \textbf{2. Severe prosody problems:} obviously wrong pause positions (pausing where one should not, or not pausing where one should); completely disordered rhythm (erratic speech rate); significantly misplaced stress/emphasis; tone seriously mismatched with semantics (e.g., reading sad content in a cheerful tone).
  \item[\textbullet] \textbf{3. Unacceptable sound quality/timbre:} obvious robotic/mechanical voice; severe distortion, noise, popping; abrupt incoherent timbre; abnormally obvious breathing/aspiration sounds.
\end{itemize}
\textbf{Second priority -- Expressiveness and naturalness (determines the specific score above 6):}\\[1pt]
When no first-priority problem exists, evaluate from the following to set the 6--10 score:
\begin{itemize}[nosep,leftmargin=1.5em]
  \item[\textbullet] \textbf{1. Speech naturalness and fluency:} moderate, stable speech rate; natural intonation; smooth word connections; no unnatural lengthening or rushing.
  \item[\textbullet] \textbf{2. Emotional expression appropriateness:} tone matches the text's emotion; stress/emphasis appropriate; some expressiveness; not too flat or exaggerated.
  \item[\textbullet] \textbf{3. Pronunciation clarity and accuracy:} each character clear; polyphonic characters handled correctly; neutral tone / erhua natural; only slight articulation slurring.
  \item[\textbullet] \textbf{4. Overall listening comfort:} pleasant timbre; only slight mechanical feel; tiny flaws that do not affect understanding; makes one willing to keep listening.
\end{itemize}

\vspace{4pt}
\noindent\textbf{III. Output}\\[2pt]
Strictly follow the format below; fill in the xxx. Do not output asterisks. For ranking, use the sample format ``1=2>4=5>3'', connecting indices with ``>'' and ``=''.\\[1pt]
\textbf{Speech 1 analysis:} xxx.\\
\textbf{Speech 2 analysis:} xxx.\\
\textbf{Speech 3 analysis:} xxx.\\
$\cdots$\\
\textbf{Speech i analysis:} xxx.\\
\textbf{Speech 1 gets} xxx \textbf{points, Speech 2 gets} xxx \textbf{points, \ldots, Speech i gets} xxx \textbf{points.}\\
\textbf{Ranking of the i audio clips:} xxx.\\[1pt]
Note: reply strictly in this format; output nothing else; do not output strange symbols such as asterisks.

\end{tcolorbox}

\captionof{listing}{Fixed-cardinality teacher prompt ($N{=}8$; identical rubric to Listing~\ref{lst:general}, only the audio count and output template are fixed).}
\label{lst:fixed}
\begin{tcolorbox}[
  colback=white,
  colframe=black,
  coltitle=white,
  colbacktitle=black,
  fonttitle=\bfseries\small,
  title={Fixed-cardinality prompt for teacher ($N{=}8$ as an example)},
  breakable,
  left=4pt, right=4pt, top=2pt, bottom=2pt,
]

\noindent[Same expert role, task description, scoring rubric (Section I), and core quality dimensions (Section II) as Listing~\ref{lst:general}. Only the output template is fixed to exactly $8$ audios synthesized from the text.]

\vspace{4pt}
\noindent\textbf{III. Output (fixed $N{=}8$)}\\[2pt]
Strictly follow the format below; fill in the xxx. Do not output asterisks. For ranking, use the sample format ``1=2>4=5>3'', connecting indices with ``>'' and ``=''.\\[1pt]
\textbf{Speech 1 analysis:} xxx.\\
\textbf{Speech 2 analysis:} xxx.\\
\textbf{Speech 3 analysis:} xxx.\\
\textbf{Speech 4 analysis:} xxx.\\
\textbf{Speech 5 analysis:} xxx.\\
\textbf{Speech 6 analysis:} xxx.\\
\textbf{Speech 7 analysis:} xxx.\\
\textbf{Speech 8 analysis:} xxx.\\
\textbf{Speech 1 gets} xxx \textbf{points, \ldots, Speech 8 gets} xxx \textbf{points.}\\
\textbf{Ranking of the 8 audio clips:} xxx.\\[1pt]
Note: reply strictly in this format; output nothing else; do not output strange symbols such as asterisks.

\end{tcolorbox}

\section{Multi-Candidate Aggregation for Pairwise Evaluation}
\label{app:pairwise-scaling}

A pairwise judge assigns scores to only two candidates at a time. To evaluate a sample containing more than two candidates, we use one candidate as a shared anchor, compare it separately with every other candidate, and align all pairwise scores to the same anchor scale before aggregation. Suppose candidate $A$ is the anchor and the judge returns scores $(s_A^{(j)},s_j)$ for comparison $A/j$. We rescale that pair by $10/s_A^{(j)}$:
\begin{equation}
\widetilde{s}_A^{(j)}=10,
\qquad
\widetilde{s}_j=10\frac{s_j}{s_A^{(j)}}.
\end{equation}
The anchor score is averaged across its comparisons, while every other candidate uses its corresponding rescaled score. Hence, for $n$ candidates,
\begin{equation}
S_A=\frac{1}{n-1}\sum_{j\ne A}\widetilde{s}_A^{(j)},
\qquad
S_j=\widetilde{s}_j.
\end{equation}
This places all candidates on a common scale defined by the same anchor score and therefore yields a directly comparable ranking.

For example, consider four candidates $A,B,C,D$ and the three pairwise evaluations
\begin{equation}
A/B=(8,6),\qquad A/C=(9,8),\qquad A/D=(8,10).
\end{equation}
Scaling the score of $A$ to $10$ in every pair gives
\begin{equation}
\begin{aligned}
A/B &= (10,7.50),\qquad
A/C = (10,8.89),\\
A/D &= (10,12.50).
\end{aligned}
\end{equation}
Averaging the three aligned scores of $A$ produces the aggregated scores
\begin{equation}
(S_A,S_B,S_C,S_D)=(10.00,7.50,8.89,12.50),
\end{equation}
and thus the normalized ranking is $D>A>C>B$. If scores, rather than only the ranking, must be reported on the original $1$--$10$ scale, we apply one final uniform scaling by $10/\max_i S_i$. In this example, the factor is $10/12.5=0.8$, yielding
\begin{equation}
(S_A',S_B',S_C',S_D')=(8.00,6.00,7.11,10.00).
\end{equation}
Because this final operation multiplies every score by the same positive constant, it preserves the ranking $D>A>C>B$.

\section{Ethical Statement}
Improved speech evaluation and alignment can raise the quality of synthetic voices, but the same tools can be misused (e.g., to optimize convincing voice clones for impersonation). We use only properly licensed/consented data and recommend that reward-driven TTS deployment be paired with provenance, watermarking, and consent safeguards. Our reward model is intended for quality assessment, not for identifying or surveilling speakers.


\end{document}